\documentclass[sigplan
,nonacm]{acmart}

\usepackage{tikz}
\usepackage{amsmath}
\usepackage{bm}
\usepackage{multirow}
\usepackage{threeparttable}
\usepackage{tabularx}
\usepackage{listings}

\usepackage[dvipsnames]{xcolor}

\usepackage[multiuser,inline,nomargin
]{fixme}

\FXRegisterAuthor{zhengrong}{Envzhengrong}{\color{Red} Zhengrong}

\FXRegisterAuthor{xiao}{exiao}{\color{Plum} Xiao}

\newcommand{\firstparagraph}[1]{}
\renewcommand{\firstparagraph}[1]{\noindent\textbf{#1:}}
\newcommand{\myparagraph}[1]{}
\renewcommand{\myparagraph}[1]{\vspace{0.05in} \noindent\textbf{#1:}}
\newcommand{\paragraphsentence}[1]{}
\renewcommand{\paragraphsentence}[1]{\vspace{0.05in} \noindent\textbf{#1.}}
\newcommand{\paragraphcite}[2]{}
\renewcommand{\paragraphcite}[2]{\vspace{0.05in} \noindent\textbf{#1}~\cite{#2}}

\usetikzlibrary{decorations.pathreplacing,calligraphy}
\newcommand*\circled[1]{\tikz[baseline=(char.base)]{
  \node[shape=circle,fill,inner sep=1.5pt, scale=0.75,color=black] (char) {\textcolor{white}{\textbf{#1}}};}}

\usepackage[nameinlink]{cleveref}

\begin{document}
\title{ALCHEMY: Modular Auto-Parallel GPU Compilation for Lattice-Based Cryptography}

\titlenote{\textbf{Version Note:} This manuscript was submitted to a
conference for peer review on September 9, 2026. We recently became
aware of related work that was posted on arXiv after our submission.
To document this timeline, we are making the submitted version
publicly available while we continue to revise the manuscript.}

 \author{Xingyu Jiang}
\affiliation{%
  \institution{The Chinese University of Hong Kong}
  \city{Hong Kong}
  \country{China}
}
\email{jiangxingyu@link.cuhk.edu.hk}

 \author{Chenya Sun}
\affiliation{%
  \institution{The Chinese University of Hong Kong}
  \city{Hong Kong}
  \country{China}
}
\email{ashlynsun0923@link.cuhk.edu.hk}

\author{Xiao Liang}
\affiliation{%
  \institution{The Chinese University of Hong Kong}
  \city{Hong Kong}
  \country{China}
}
\email{xiaoliang@cuhk.edu.hk}
 
\author{Zhengrong Wang}
\affiliation{%
  \institution{The Chinese University of Hong Kong}
  \city{Hong Kong}
  \country{China}
}
\email{zhengrongwang@cuhk.edu.hk}


\begin{abstract}
    As post-quantum deployment accelerates, lattice-based cryptography increasingly
spans KEMs, signatures, and proof systems. Although these workloads share
highly parallel polynomial arithmetic, their GPU implementations remain mostly
handwritten and scheme-specific, entangling reusable computation with
protocol-specific scheduling and control flow. This fragmentation creates a
recurring engineering burden, widens the gap between cryptography and GPU
expertise, and leaves demanding prover workloads such as lattice-SNARK
pipelines without reusable infrastructure.

We present ALCHEMY, a compiler framework that turns this manual optimization
problem into a structured compilation problem. ALCHEMY combines a ring-aware
polynomial substrate, a structured kernel contract, and an MLIR-based lowering
pipeline to generate fused GPU implementations while keeping protocol-specific
logic explicit and bounded. We instantiate one stack across Kyber, Dilithium
and LaBRADOR, and evaluate both core polynomial kernels and end-to-end protocols.
Across the end-to-end workloads, ALCHEMY achieves geomean speedups of
1.30$\times$ over state-of-the-art NVIDIA cuPQC for Kyber and 1.10$\times$ for
Dilithium, (up to 1.44$\times$). For LaBRADOR, ALCHEMY provides the first
efficient GPU implementation and achieves roughly 100$\times$ the throughput of
the state-of-the-art CPU implementation. We will open-source ALCHEMY and
the protocol implementations to support the community in building
high-throughput, GPU-accelerated lattice-based cryptography.

\end{abstract}

\maketitle 

\pagestyle{plain} 

\lstdefinelanguage{MLIR}{
    sensitive=true,
    alsoletter={.\%},
    morecomment=[l]{//},
    morecomment=[s]{/*}{*/},
    morestring=[b]",
    morekeywords={scf.for, scf.yield, arith.constant, arith.addi,
        func.func, func.return,
        alcm.tensor_to_poly, alcm.ntt, alcm.poly_to_tensor},
    classoffset=1,
    morekeywords={iter_args, step, to, into},
    classoffset=0
}
\lstdefinelanguage{CUDA}[ISO]{C++}{
    classoffset=1,
    morekeywords={__global__, __device__, __host__, __shared__,
        __constant__, __managed__, __restrict__,
        __forceinline__, __noinline__, __launch_bounds__,
        __syncthreads, __syncwarp, __threadfence,
        threadIdx, blockIdx, blockDim, gridDim, warpSize,
        dim3, cudaError_t, cudaStream_t,
        cudaSuccess, cudaMalloc, cudaFree, cudaMemcpy,
        cudaMemcpyAsync, cudaDeviceSynchronize,
        cudaGetLastError, cudaGetErrorString,
        cudaStreamCreate, cudaStreamSynchronize,
        cudaEventCreate, cudaEventRecord, cudaEventSynchronize,
        cudaEventElapsedTime},
    classoffset=0
}
\lstset{
    language=MLIR,
    basicstyle=\ttfamily\footnotesize,
    keywordstyle={[1]\color{blue}\bfseries},
    keywordstyle={[2]\color{purple!80!black}\bfseries},
    commentstyle=\color{gray}\itshape,
    stringstyle=\color{teal},
    identifierstyle=\color{blue!50!black},
    columns=fullflexible,
    keepspaces=true,
    breaklines=true,
    frame=single,
    xleftmargin=0.4em,xrightmargin=0em,
    framexleftmargin=0.4em, framexrightmargin=0em,
    framextopmargin=0em, framexbottommargin=0em,
    showstringspaces=false
}

\section{Introduction}
\label{sec:introduction}

Quantum computing threatens modern
cryptography~\cite{shor1994algorithms,simon1994power,grover1996fast}, and
``harvest now, decrypt later'' attacks already endanger long-lived data. NIST
has responded with the first post-quantum cryptography (PQC) standards, FIPS
203--205~\cite{nist2024fips203,nist2024fips204,nist2024fips205,
nistfips206status2025}, and is developing additional standards, while agencies
such as the NSA require completion of the transition by the early
2030s~\cite{nsa2022cnsa2}. Efficient, secure implementations are therefore an
immediate priority.

\emph{Lattice cryptography}, a leading PQC family, rests on well-studied
problems such as Learning with Errors (LWE), Short Integer Solution (SIS), and
their ring/module variants~\cite{regev2009lattices,ajtai1996generating,
lyubashevsky2010ideal,langlois2015worst}, which admit
worst-case-to-average-case reductions and have resisted two decades of
cryptanalysis. Beyond standardized KEMs and signatures, lattices support fully
homomorphic encryption~\cite{gentry2009fully},
classical verification of quantum computation~\cite{mahadev2018classical}, and
succinct arguments~\cite{beullens2023labrador,nguyen2024greyhound}.

Despite their data-parallel polynomial arithmetic, lattice schemes are hard to
implement efficiently on GPUs. Their full protocols mix NTTs, sampling,
reduction, packing, and representation changes across multiple domains and
moduli; mapping this mix to threads, memory, and synchronization requires
expertise far removed from protocol design. Cryptographers reason about
algebraic and security invariants, whereas GPU programmers must control thread
organization, shared-memory placement, synchronization, and many
hardware-specific details.  Forcing both concerns into low-level kernels creates
a widening expertise gap and makes the resulting code difficult for either
community to maintain.

Existing GPU work~\cite{gupta2020pqc,wan2021teslac,nejatollahi2021exploring,
ono2021automatic,gao2022cunh,jung2021over,wan2022novel,lee2022tensorcrypto,
fan2023tensorfhe,zhou2024convkyber,ji2024hi,shen2025cuml,lee2024high,
shen2024high,zhou2025ml,dai2025golf,jiao2025neo} consequently relies on
customized, per-protocol kernels. This creates three problems: common
arithmetic and data layouts are repeatedly reimplemented; hardware-specific
code obscures correctness and side-channel invariants; and each new
construction incurs a from-scratch GPU engineering effort. Accelerating a
lattice scheme thus remains a custom project rather than a reusable
compilation task. Moreover, upstream fixes and protocol changes do not
transfer cleanly to separately optimized GPU ports, increasing both
engineering cost and the risk of semantic drift.

Lattice-based succinct non-interactive arguments of knowledge,
\emph{SNARKs}~\cite{kilian1992note,micali1994cs,bitansky2017hunting}, make these
problems particularly visible: they combine deep polynomial computation with
irregular projection, verification, packing, and proof logic.
\emph{LaBRADOR}~\cite{beullens2023labrador,nguyen2024greyhound} is a
representative case and underlies applications including anonymous
credentials~\cite{bootle2023framework,argo2024practical}, blind
signatures~\cite{bootle2023framework}, verifiable random
functions~\cite{esgin2021practical,esgin2023efficient}, and group/ring
signatures~\cite{chatterjee2021compact,lyubashevsky2021shorter,
lyubashevsky2022bloom}, yet lacks an efficient open-source GPU implementation.
Unlike the relatively regular hot paths of KEMs and signatures, LaBRADOR mixes
large polynomial pipelines with protocol-level projection and verification.  It
is therefore a strong stress test for an abstraction intended to extend beyond
one scheme or one class of primitives.

\myparagraph{Insight: separate arithmetic/scheduling/protocol logic} 
Across KEMs, signatures, and proof systems, polynomial representations,
arithmetic, reductions, and transforms recur, but their GPU schedules and the
surrounding protocol operations differ. Our key insight is to separate the
three concerns that handwritten implementations entangle: shared lattice
arithmetic, protocol-specific logic, and GPU execution scheduling. This calls
for a typed polynomial substrate, a compiler-visible scheduling contract, and
modular extension points for scheme-specific operations. The substrate captures
what an operation means across rings, moduli, and representations; the contract
exposes the dependence and memory information required for GPU mapping; and the
extension boundary keeps irregular scheme logic explicit without forcing it
into the common layer.

Building on this insight, we introduce \emph{ALCHEMY},\footnote{\emph{ALCHEMY}
stands for \textbf{A}utomatic \textbf{L}attice-Crypto \textbf{C}ompiler for
\textbf{H}igh-Throughput GPU \textbf{E}xecution via \textbf{M}odular
La\textbf{Y}ering.} a modular, auto-parallelizing GPU compiler for lattice-based
cryptography.  \circled{1} Its typed, ring-aware polynomial substrate captures common
arithmetic across representations, moduli, and domains. \circled{2} Its
structured operation contract exposes dependences, parallel structure, and
memory intent, allowing the compiler to parallelize eligible computation, map it
to GPU warps, fuse operators, and insert synchronization. \circled{3} Its
modular operator interface lets developers plug in protocol-specific
operations -- such as sampling, hashing, packing, and verification
logic -- without modifying the shared substrate or compiler. An MLIR-based
pipeline lowers the result to fused GPU code while preserving sequential and
protocol-specific boundaries. Thus, developers state protocol structure and
implement only the missing scheme operators, while the compiler manages parallel
decomposition and hardware mapping for the reusable portion. This division keeps
cryptographic intent visible in the frontend and hardware decisions inside
analyzable compiler passes, rather than scattering both across handwritten CUDA
kernels.

We leverage ALCHEMY to instantiate Kyber, Dilithium, and LaBRADOR, which
exercise different arithmetic, control flow, packing, and proof logic. All three
reuse the same substrate and compiler passes, with protocol-specific logic
provided through the modular interface.  This range tests both conventional,
throughput-oriented lattice cryptography and a substantially deeper prover workload.
Our contributions are as follows:

\begingroup
\setlength{\listisep}{3pt}
\begin{itemize}
    \setlength{\itemsep}{0pt}
    \setlength{\parsep}{0pt}
    \item We identify the core failure mode in GPU-accelerated lattice cryptography:
        naturally parallel arithmetic is buried in protocol-specific kernels
        and ad hoc scheduling, making acceleration difficult to reuse and
        extend.
    \item We introduce a modular, auto-parallelizing compiler that combines a
        ring-aware substrate, a structured operation contract, and an
        MLIR-based pipeline to map eligible parallel work automatically while
        preserving sequential boundaries.
    \item We instantiate ALCHEMY across Kyber, Dilithium, and LaBRADOR,
        demonstrating reuse across distinct protocol structures. Relative to
        state-of-the-art cuPQC, ALCHEMY achieves geomean throughput speedups of
        1.30$\times$ for Kyber and 1.10$\times$ for Dilithium, with up to
        1.44$\times$ speedup. For LaBRADOR, it provides the first efficient GPU
        implementation and outperforms the LaZer CPU baseline by roughly 100$\times$.
\end{itemize}
\endgroup

\section{Background}
\label{sec:background}

\subsection{Lattice Workloads and Their Shared Structure}
\label{sec:background-lattice}

Many practical lattice schemes derive from Learning with Errors (LWE) and its
ring and module variants~\cite{regev2009lattices,lyubashevsky2010ideal,
langlois2015worst}. Their arithmetic is commonly expressed over a negacyclic
polynomial ring
\[
    R_q = \mathbb{Z}_q[x]/(x^N+1),
\]
where $N$ is typically a power of two and coefficients are reduced modulo $q$.
A representative module-LWE instance has the form
\[
    \bm{t}=\bm{A}\bm{s}+\bm{e}\pmod q,
\]
where $\bm{A}\in R_q^{k\times \ell}$ is public and uniformly distributed,
while the secret $\bm{s}\in R_q^\ell$ and error $\bm{e}\in R_q^k$ have small
coefficients. Protocol execution therefore reduces much of its cost to
polynomial matrix--vector arithmetic.

Schemes instantiate this structure differently. Kyber and Dilithium use
degree-256 polynomials but moduli 3329 and 8380417, respectively; LaBRADOR
uses degree-64 polynomials and represents larger moduli with several small
Chinese Remainder Theorem (CRT) primes. Table~\ref{tab:mapping-evidence}
illustrates these ring differences through their NTT mappings, while
Table~\ref{tab:eval-workload-params} summarizes the complete workload
parameters. Across these rings, NTT/INTT, pointwise multiplication, reduction,
and polynomial-vector arithmetic form a shared substrate. Sampling, hashing,
packing, rejection, and proof logic instead reflect each protocol's control
flow and representation. This shared arithmetic inside distinct protocol
dataflows is the reuse boundary that ALCHEMY targets.

\subsection{GPU Execution and Resource Tradeoffs}

\begin{figure}[t]
    \centering
    \includegraphics[width=\columnwidth]{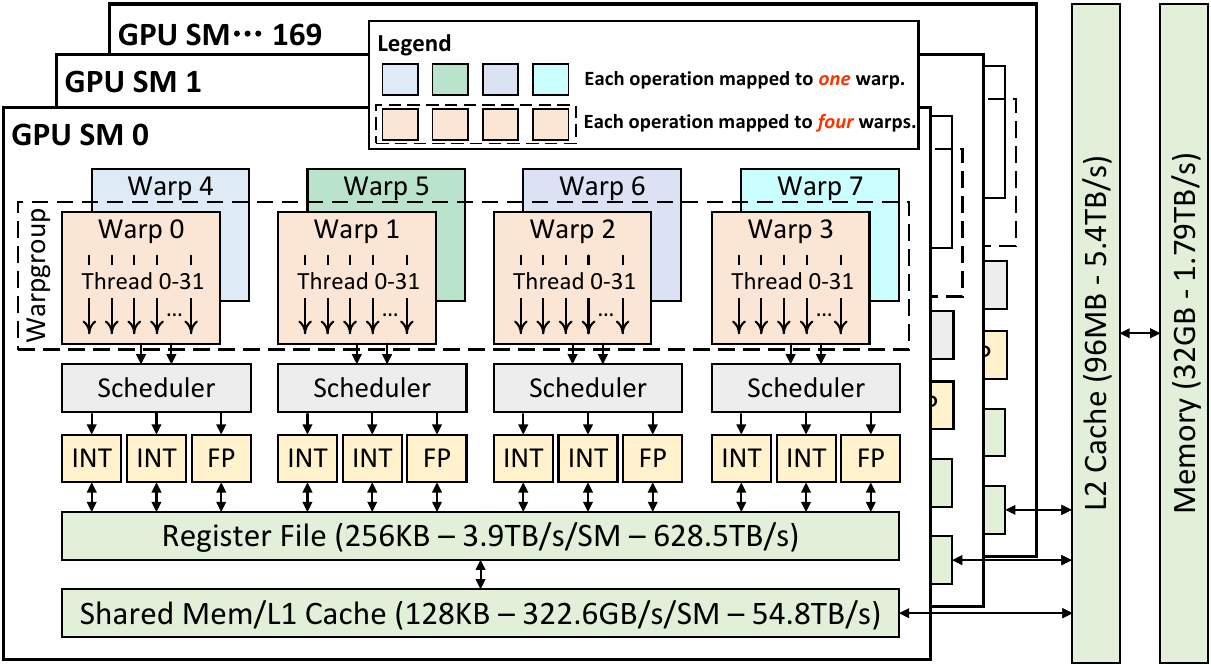}
    \vspace{-0.1in}
    \caption{GPU hierarchy with warp/warpgroup mapping.}
    \label{fig:gpu_arch}
    \vspace{-0.1in}
\end{figure}

\myparagraph{Hardware Hierarchy} As Figure~\ref{fig:gpu_arch} shows, a GPU
provides massive parallelism through a hierarchical hardware organization. A
chip contains many streaming multiprocessors (SMs), and each SM is divided into
four parallel scheduler subpartitions. Each SM contains private registers and L1
cache/shared memory.  Outside the SMs, an L2 cache and global memory serve
chip-wide data.

\myparagraph{Execution Hierarchy} CUDA programs this hardware with a
corresponding execution hierarchy. A kernel launches scalar \emph{threads};
hardware executes consecutive groups of 32 threads as \emph{warps}, the basic
SIMT scheduling unit. Multiple warps form a \emph{thread block} (or block),
which remains on one SM and can synchronize through shared memory. We use
\emph{warpgroup} consistently for four consecutive, cooperating warps in a
block, matching the four subpartitions of the SM.

\myparagraph{Scheduling Complexity} Scheduling a complex GPU kernel requires
manually coordinating computation, communication, and data placement across both
hierarchies. Registers are thread-private, warp shuffles exchange their values
within a warp, shared memory communicates across a block, and global memory
carries chip-wide or persistent data. The programmer must also place
synchronization correctly, orchestrate synchronous and asynchronous data
movement, and control resource use: excessive register state or shared-memory
allocation reduces the work that can reside concurrently on an SM. These coupled
decisions determine both locality and parallel utilization.

\subsection{Challenges: Mapping Fragmentation}
\label{sec:background-challenges}

This complex orchestration makes mapping the broad range of lattice cryptography
workloads onto GPUs a significant challenge. Rings differ in degree, modulus,
and representation; protocols add distinct sampling, hashing, packing, and
control flow; and even the same operation can benefit from different schedules.
Figure~\ref{fig:gpu_arch} and Table~\ref{tab:mapping-evidence}-A illustrate this
choice for one NTT: it can be mapped to one warp or one warpgroup. Each mapping
exposes different parallelism and consumes different amounts of registers,
shared memory, and barriers, producing different performance.

\begin{table*}[t]
    \centering
    \small
    \setlength{\tabcolsep}{3pt}
    \begin{tabular}{ccccccccc}
        \hline
        \multicolumn{9}{l}{\textbf{Panel A: Isolated NTT resource use and
            performance.}} \\
        \hline
        Use & Ring / representation & $N$ & Mapping & Threads/poly &
        Regs/thread & Smem/poly & Barriers & NTT throughput \\
        \hline
        Kyber & $\mathbb{Z}_{3329}$ & 256 & warp &
            32 & 30 & 0 B & 0 & 1552 M/s \\
        Kyber & $\mathbb{Z}_{3329}$ & 256 & warpgroup &
            128 & 14 & 512 B & 2 & 1335 M/s \\
        Dilithium & $\mathbb{Z}_{8380417}$ & 256 & warpgroup &
            128 & 19 & 1024 B & 2 & 761 M/s \\
        LaBRADOR & small-prime CRT limb & 64 & warp &
            32 & 26 & 0 B & 0 & 7787 M/s \\
        \hline
        \multicolumn{9}{l}{\textbf{Panel B: End-to-end mappings of the same
            Kyber KeyGen pipeline.}} \\
        \hline
        Protocol & Variant & Batch & Mapping &
            \multicolumn{2}{c}{Throughput (M/s)} &
        \multicolumn{2}{c}{Relative to cuPQC} & Winner \\
        \hline
        Kyber KeyGen & 512 ($K=2$) & 10k & warp / warpgroup &
            \multicolumn{2}{c}{22.47 / 22.54} &
            \multicolumn{2}{c}{+10.6\% / +10.9\%} & warpgroup \\
        Kyber KeyGen & 512 ($K=2$) & 100k & warp / warpgroup &
            \multicolumn{2}{c}{23.48 / 24.10} &
            \multicolumn{2}{c}{+14.7\% / +17.7\%} & warpgroup \\
        Kyber KeyGen & 768 ($K=3$) & 10k & warp / warpgroup &
            \multicolumn{2}{c}{22.26 / 20.29} &
            \multicolumn{2}{c}{+11.2\% / +1.4\%} & warp \\
        Kyber KeyGen & 768 ($K=3$) & 100k & warp / warpgroup &
            \multicolumn{2}{c}{23.14 / 22.74} &
            \multicolumn{2}{c}{+4.0\% / +2.3\%} & warp \\
        Kyber KeyGen & 1024 ($K=4$) & 10k & warp / warpgroup &
            \multicolumn{2}{c}{17.69 / 11.25} &
            \multicolumn{2}{c}{+58.1\% / +0.5\%} & warp \\
        Kyber KeyGen & 1024 ($K=4$) & 100k & warp / warpgroup &
            \multicolumn{2}{c}{18.45 / 12.54} &
            \multicolumn{2}{c}{+49.0\% / +1.3\%} & warp \\
        \hline
    \end{tabular}
    \caption{Mapping tradeoffs at two scopes. Panel~A compares resource use
        and isolated NTT performance across protocol rings; Panel~B compares
        warp and warpgroup mappings of complete Kyber KeyGen. Measurements
        use the platform in \S~\ref{sec:evaluation}.}
    \label{tab:mapping-evidence}
    \vspace{-0.2in}
\end{table*}

At protocol scope, the choice of mapping
becomes more context-dependent across phases and
batch sizes. Table~\ref{tab:mapping-evidence}-A makes the tradeoff concrete:
the Kyber warpgroup uses fewer registers but adds shared memory and barriers,
while the preferred mapping also varies across rings, e.g. warpgroup for
Dilithium and warp for smaller-degree LaBRADOR NTTs.
Table~\ref{tab:mapping-evidence}-B compares two implementations of the same
Kyber KeyGen: one maps a keypair to a warp and keeps most polynomial state in
registers, while the other uses a warpgroup and shared memory for cross-warp
exchange. Because sampling, NTT, multiplication, accumulation, and packing
coexist in the fused kernel, the best mapping depends on combined live state,
communication, and concurrency, and changes with module dimension and batch
size.

Such huge combination problems have led to two practical obstacles: \circled{1}
fragmented, scheme-specific designs that are difficult to reuse, and \circled{2}
prohibitive engineering cost for prototyping and auditing alternative schedules.
Handwritten kernels hard-code one point in this coupled design space precisely
when rapid exploration is most valuable.

\subsection{ALCHEMY's Solution: an Overview}

Our key insight is to separate reusable lattice semantics from context-dependent
GPU scheduling while keeping both visible in one structured program. Common
polynomial operators capture what a computation means; protocol-specific
operators plug into the same representation; and compiler chooses fusion,
placement, and parallel dispatch from the surrounding dataflow. This division
makes mappings replaceable without rewriting for every protocol.

\begin{figure}[t]
    \centering
    \includegraphics[width=0.75\columnwidth]{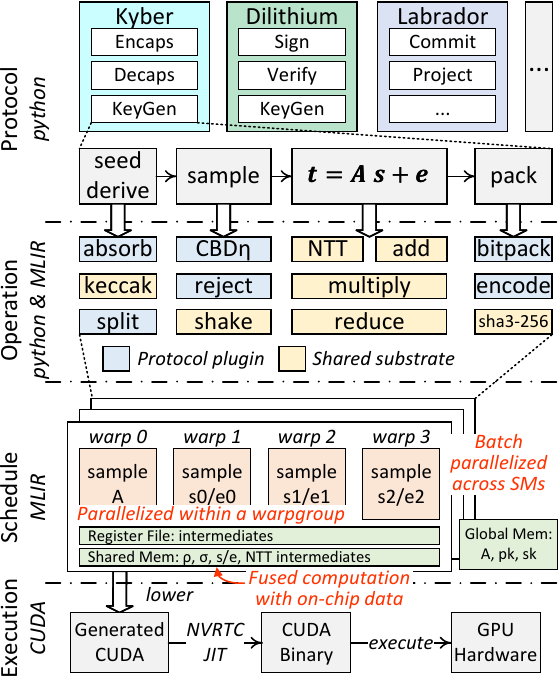}
    \vspace{-0.1in}
    \caption{ALCHEMY's four-layer overview.}
    \label{fig:layered_path}
    \vspace{-0.1in}
\end{figure}

Figure~\ref{fig:layered_path} realizes this insight in four layers, using Kyber
KeyGen as an example. The protocol layer describes seed derivation, sampling,
$\bm{t}=\bm{A}\bm{s}+\bm{e}$, and packing. The operation layer combines shared
operators, such as Keccak/SHAKE and polynomial arithmetic, with plugins for
sampling, encoding, and other scheme-specific logic (boxes not in their precise
execution order); \S~\ref{sec:instantiation} gives the complete protocol
flow.

The scheduling layer maps each operation to a thread, warp, or warpgroup,
exposes independent operations across warps and batches across SMs, fuses
compatible work, and places values in registers, shared memory, or global
memory. The execution layer lowers this schedule to CUDA and JIT-compiles the
GPU binary. \S~\ref{sec:substrate} presents the reusable substrate;
\S~\ref{sec:contract-pipeline} describes its contracts and auto-parallel
lowering; and \S~\ref{sec:instantiation} presents the protocol plugins.

\section{Ring-Aware Polynomial Substrate}
\label{sec:substrate}

Operations defined over the rings defined in Section
\ref{sec:background-lattice} dominate the cost, e.g., the NTT and addition.
Therefore, ALCHEMY introduces a \emph{ring-aware} substrate that tracks not only
shape and scalar width, but also the \emph{algebraic semantics} and the
\emph{layout} of every ring element. This separates the concerns of
cryptographers and GPU programmers, and makes these operations
first-class citizens shared across protocols.

\subsection{Typed Polynomials}
\label{sec:typed-polynomials}

The substrate is built around the \emph{polynomial} as a typed IR value. Every
polynomial carries a set of \emph{attributes}, which fall into two groups.  The
\emph{algebraic attributes} -- degree $N$, the ring it lives in, its domain (time
or NTT), and element width -- describe what the value \emph{is} mathematically;
the algorithm developer chooses these when writing a protocol.  The \emph{layout
attributes} -- whether the coefficients are distributed across a warp or a larger
execution group, and whether they are stored in strided or contiguous
form -- describe how the value is \emph{realized} on the GPU; these are left to
the compiler, which fills them in during lowering. The type system keeps both
groups explicit, so a value never loses either its algebraic meaning or, once
chosen, its physical layout.

Consider applying NTT and multiplying two polynomials, written in ALCHEMY's
MLIR-based IR.  Because the domain is part of the type, the compiler checks
algebraic semantics statically: applying \texttt{poly\_mul} to a time-domain
value, or values in different domains, is a type error.  This ensures
correctness instead of silently producing a wrong result.

\vspace{-0.1in}
\lstset{language=MLIR}
\begin{lstlisting}
// two polynomials in the same ring, time domain
%a, %b : !alcm.poly<256, q=3329, 0, "time">

// transform to NTT domain: same ring element,
// only its representation changes
%an = alcm.ntt(%a) : !alcm.poly<256, q=3329, 0, "time">
                  -> !alcm.poly<256, q=3329, 0, "ntt">
%bn = alcm.ntt(%b)  // ... likewise ...

// pointwise multiply, well-typed only in NTT domain
%c = alcm.poly_mul(%an, %bn)
   : !alcm.poly<256, q=3329, 0, "ntt">
\end{lstlisting}
\vspace{-0.1in}

The example uses a single-prime \texttt{poly}, but a ring element may appear in
several equivalent representations depending on the algebraic stage. A
\texttt{polx} value is the same element expanded into a CRT bundle over the
modulus set, the form used in multiplication-heavy phases, and a \texttt{polz}
value is a lifted multi-limb form used for decomposition and reconstruction.
Vector forms such as \texttt{polyvec} and \texttt{polxvec} capture regular
collections without erasing their polynomial semantics. These are different
\emph{views} of one mathematical object: moving between them is a
\emph{representation transition} that changes the layout, not the element, so
the algebraic meaning is invariant across the transition.

\subsection{Operators Over the Substrate}
\label{sec:substrate-operators}

On top of these types, Table~\ref{tab:substrate-op-taxonomy} defines a compact
family of polynomial operators that capture the bulk of shared work across
protocols. The \emph{signature} column gives each operator's full type over the
polynomial types above, i.e.\ which representations it consumes and produces.

\begin{table}[ht]
    \centering
    \small
    \setlength{\tabcolsep}{4pt}
    \begin{tabular}{lll}
        \hline
        Family & Representative op & Signature \\
        \hline
        Algebraic & \texttt{ntt} & \texttt{poly} $\to$ \texttt{poly} \\
        ops     & \texttt{poly\_add} & (\texttt{poly}, \texttt{poly})
            $\to$ \texttt{poly} \\
        & \texttt{poly\_scale} & \texttt{poly} $\to$ \texttt{poly} \\
        & \texttt{polyvec\_reduce} & \texttt{polyvec} $\to$ \texttt{poly} \\
        \hline
        Representation & \texttt{polx\_frompoly} & \texttt{poly} $\to$ \texttt{polx} \\
        transitions & \texttt{polx\_topoly} & \texttt{polx} $\to$ \texttt{poly} \\
        & \texttt{polz\_decompose} & \texttt{polz} $\to$ \texttt{polxvec} \\
        \hline
    \end{tabular}
    \caption{Core operator taxonomy in the substrate.}
    \label{tab:substrate-op-taxonomy}
    \vspace{-0.2in}
\end{table}

ALCHEMY groups these operators into two families. \circled{1} \emph{Algebraic
ops} are generic ring arithmetic: NTT/INTT, modular addition
and subtraction, multiplication, scaling, and reductions
over vectors of polynomials. They are scheme-agnostic in purpose, even though
the exact modulus set and lowering strategy are ring-dependent. \circled{2}
\emph{Representation transitions} convert values between \texttt{poly},
\texttt{polx}, \texttt{polz}, and their vector variants; they belong in the
common substrate because many protocols rely on the same moves between
time-domain arithmetic, CRT-NTT arithmetic, and lifted decomposition. Operations
that stay protocol-specific, such as hashing, sampling, and packing, are not
forced into this substrate but plugged into the same IR surface as specialized
operators.

\myparagraph{Takeaway} The substrate is not merely a library of polynomial
kernels but a typed contract that makes ring semantics, representation choices,
and layout constraints visible to the compiler. Once this information is
explicit in the IR, the compilation pipeline (\S~\ref{sec:contract-pipeline})
can lower, schedule, and optimize polynomial computations in a structured,
cross-protocol way.

\section{Compilation Pipeline}
\label{sec:contract-pipeline}

ALCHEMY uses Python as its frontend for its expressiveness and ease of use.
Optimizing arbitrary Python, however, would force the compiler to recover intent
from brittle graph-shape matching, which is fragile and rarely transfers across
protocols. What we want instead is a constrained subset that keeps the frontend
convenient while making the workload legible to the compiler.

Protocols are therefore written against a \emph{structured contract}, the
enforced interface between protocol code and the compiler. Within it, the
programmer specifies only algorithmic-level information: \circled{1} algebraic
semantics, implied by the choice of typed ops and representations; \circled{2}
dataflow, the dependences among operations, where every intermediate is a
well-defined typed value that follows the op interfaces -- this is also what lets
protocol-specific ops interoperate and compose with the core polynomial
substrate; and \circled{3} control flow, the high-level \texttt{if}--\texttt{else}
and loop structure, which keeps the frontend general even though it is
domain-specific, and through which the programmer may explicitly mark
parallelism (e.g., \texttt{range} vs.\ \texttt{forall}) where dependence is hard
for the compiler to analyze. Execution details -- thread and warp geometry,
memory layout, synchronization -- are left out, to be decided by the compiler. As
the running example below shows, this is enough to expose exactly what lowering
needs: what may be fused, what must stay sequential, which values may remain in
registers or shared memory, and where synchronization boundaries are safe to
insert.

\subsection{Pipeline and Running Example}
\label{sec:compilation-pipeline}

\begin{figure}[t]
    \centering
    \includegraphics[width=\linewidth]{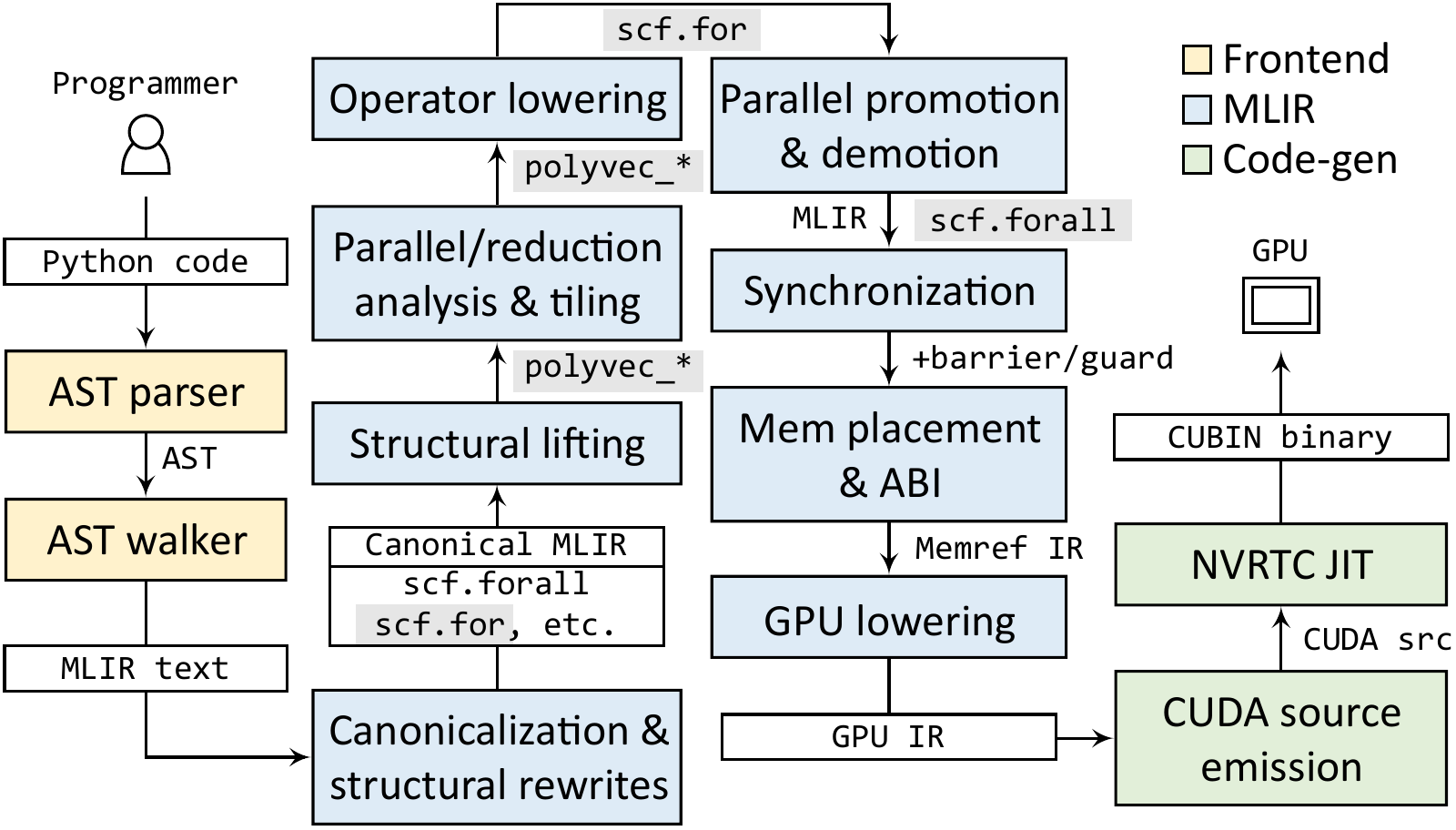}
    \vspace{-0.25in}
    \caption{MLIR compilation pipeline.}
    \label{fig:compilation_pipeline}
    \vspace{-0.15in}
\end{figure}

Figure~\ref{fig:compilation_pipeline} lists the stages of the pipeline. Given
the structured contract, kernels are lowered through a staged path from Python
down to CUBIN binaries. Each stage consumes the explicit IR structure the
previous one produced, rather than re-inferring intent from an opaque graph. To
follow the path
concretely, we use pointwise product -- common to all three protocol suites -- as
a running example, specialized here to a batched Dilithium product ($N=256$,
$q=8380417$).

\lstset{language=Python}
\begin{lstlisting}
@alcm.jit
def dilithium_ntt_mul(
    a, b, out, BATCH: alcm.jit.constexpr):
    for k in range(BATCH):
        an = alcm.ops.poly_ntt(a[k])
        bn = alcm.ops.poly_ntt(b[k])
        out[k] = alcm.ops.poly_intt(
            alcm.ops.poly_mul(an, bn))
    return out
\end{lstlisting}

\myparagraph{Contract and IR generation} Here the structured contract is
expressed by \texttt{range(BATCH)} and the \texttt{alcm.jit.constexpr}
annotation on the batch size. The \texttt{k} loop carries no cross-iteration
dependence, so the compiler is able to declare it as \texttt{alcm.ops.forall} to
explicitly state the independence. After the AST walker traverses this frontend
code, the MLIR below is emitted.

\lstset{language=MLIR}
\begin{lstlisting}
module attributes {alcm.ring_meta = {"dilithium" = {
    primes       = [8380417], /* other metadata */ }}} {
    func.func @dilithium_ntt_mul(
        %a:   tensor<8x256xi32>, // BATCH here is 8
        %b:   tensor<8x256xi32>,
        %out: tensor<8x256xi32>) -> tensor<8x256xi32> {
        %loop = scf.forall (%i) in (8) // BATCH is 8
                shared_outs(%arg = %out) ->
                (tensor<8x256xi32>) {
            // CODE: prepare poly %23
            %24 = alcm.poly_ntt(%23) :
                !alcm.poly<256, "dilithium", 0, "time"> ->
                !alcm.poly<256, "dilithium", 0, "ntt">
            // CODE: do again for bn to %28
            %29 = alcm.poly_mul(%24, %28) : (
                    !alcm.poly<256, "dilithium", 0, "ntt">,
                    !alcm.poly<256, "dilithium", 0, "ntt">
                ) -> !alcm.poly<256, "dilithium", 0, "ntt">
            // CODE: INTT to %34, write into %arg at row %i
        }
        return %loop : tensor<8x256xi32>
    }}
\end{lstlisting}

\myparagraph{Structure in the IR}
Two things are worth noting. First, the arguments and results stay
\texttt{tensor}-typed at the module boundary, while the ring semantics live on
the \texttt{poly} values inside the loop. This is deliberate: keeping the outer
shape as a \texttt{tensor} lets the pipeline reuse MLIR's mature tensor analyses
for tiling and parallelism, and the \texttt{tensor}$\to$\texttt{poly} conversion
is a pure retyping that leaves the underlying value unchanged. Second, the
independent batch loop is emitted directly as an \texttt{scf.forall}, so the
parallelism the contract declared is already explicit in the IR rather than
hidden inside a sequential loop.

\myparagraph{Lowering and code generation}
From here, bufferization turns the tensor SSA updates into in-place writes to
\texttt{out}, so the type conversions and intermediate copies the SSA form
requires collapse into no-ops. GPU lowering then makes each polynomial
register-resident: the whole \texttt{ntt}$\to$\texttt{mul}$\to$\texttt{intt}
chain runs on a single \texttt{poly\_reg} value inside one warp -- one load of
\texttt{a} and \texttt{b}, all arithmetic in registers, one store to
\texttt{out} -- rather than staging each operator through global memory. Because
the iterations are disjoint, no barrier or workspace argument is inserted.
Finally, the IR is lowered to CUDA and then CUBIN; the generated kernel calls
into \texttt{alcm::core}, the CUDA implementations of the core ops from
Section~\ref{sec:substrate-operators}.

\lstset{language=CUDA}
\begin{lstlisting}
extern "C" __global__ __launch_bounds__(256, 1)
void dilithium_ntt_mul(
    poly<256>* a, poly<256>* b, poly<256>* out) {
    using namespace alcm::crt32;
    unsigned w = threadIdx.x >> 5;
    if (w < 8) { // 8 is the batch size
        alcm::core::poly_reg<alcm::Dilithium, 256> a0;
        poly_reg_load(a0, &a[w]);
        alcm::core::poly_ntt(a0);
        // CODE: bn and poly_mul to prod
        alcm::core::poly_intt(prod);
        poly_reg_store(&out[w], prod);
    }}
\end{lstlisting}

\myparagraph{Modularity} Protocol-specific, non-polynomial ops -- hashing,
sampling, packing -- are first-class IR ops on the same surface, so they ride
the same pipeline and are parallelized and code-generated alongside polynomial
ops rather than escaping to hand-written kernels. This is what lets one modular
compiler serve structurally different protocols.

\subsection{Key Optimizations}
\label{sec:key-optimizations}

The running example above walks the common path, but two pipeline optimizations
are what set ALCHEMY's generated kernels apart, and both are enabled by the
structured contract. We introduce them here and quantify their effect in the
sensitivity study of \S~\ref{sec:sensitivity}.

\myparagraph{Auto-parallelization} The pipeline makes parallelism explicit in
the IR before any execution detail is chosen. It first lifts recurrent
computation idioms, such as reductions and vector operations, to higher-level IR
ops that carry more structure; it then analyzes how much parallelism each raised
operator exposes; and finally it lowers them back to the original dialect. Once
the independent work is visible, the same loop can be mapped at several
granularities -- across streaming multiprocessors, warpgroups, and warps -- so
the compiler chooses where to place each level of parallelism rather than fixing
it in the frontend. This also covers less regular patterns: a reduction can be
split into a two-stage form, and heterogeneous sub-tasks of one loop can be
assigned to disjoint warps that run concurrently (\emph{warp
specialization}\footnote{In AI kernels, warp specialization usually pins warps
to fixed producer/consumer roles in GEMM or attention; here we generalize to run
heterogeneous stages on different warps at once.}). The latter is the main source
of our speedup on throughput-bound workloads such as Dilithium key generation
and verification.

\myparagraph{Lazy reduction}
Modular reduction after every multiply-add is the natural way to keep
coefficients in range, but in long accumulation loops it dominates the
arithmetic. Where the contract exposes such a loop, the pass instead accumulates
partial products in a wider, temporarily unreduced register and performs a single
reduction at the end, selecting the accumulation width from the statically known
trip count so that overflow is provably impossible. The optimization pays off
when a kernel exposes long, matchable accumulation, as in LaBRADOR aggregation,
and is inert when accumulation is short or fully unrolled, as in Kyber and
Dilithium.

\section{Cross-Protocol Instantiation}
\label{sec:instantiation}

To show that ALCHEMY generalizes beyond any single protocol structure, we
instantiate its substrate and pipeline across three lattice-based protocols
that span much of the practical lattice-crypto landscape: a KEM (Kyber), a digital
signature (Dilithium), and a full SNARK prover (LaBRADOR). Across all three the
ring-aware types (\S~\ref{sec:substrate}) and the structured lowering path
(\S~\ref{sec:contract-pipeline}) are unchanged; only the hand-written,
protocol-specific operators differ.

What ties the three together is a single axis: how far the compiler can fuse a
protocol, from a fully fused warp-level kernel, to warpgroup-scale execution
with heterogeneous \emph{warp specialization}, to launch-level orchestration of
fused stages. The three instantiations sit at successive points on this axis,
and the same substrate serves all of them.

\begin{figure}[t]
    \centering
    \includegraphics[width=\linewidth]{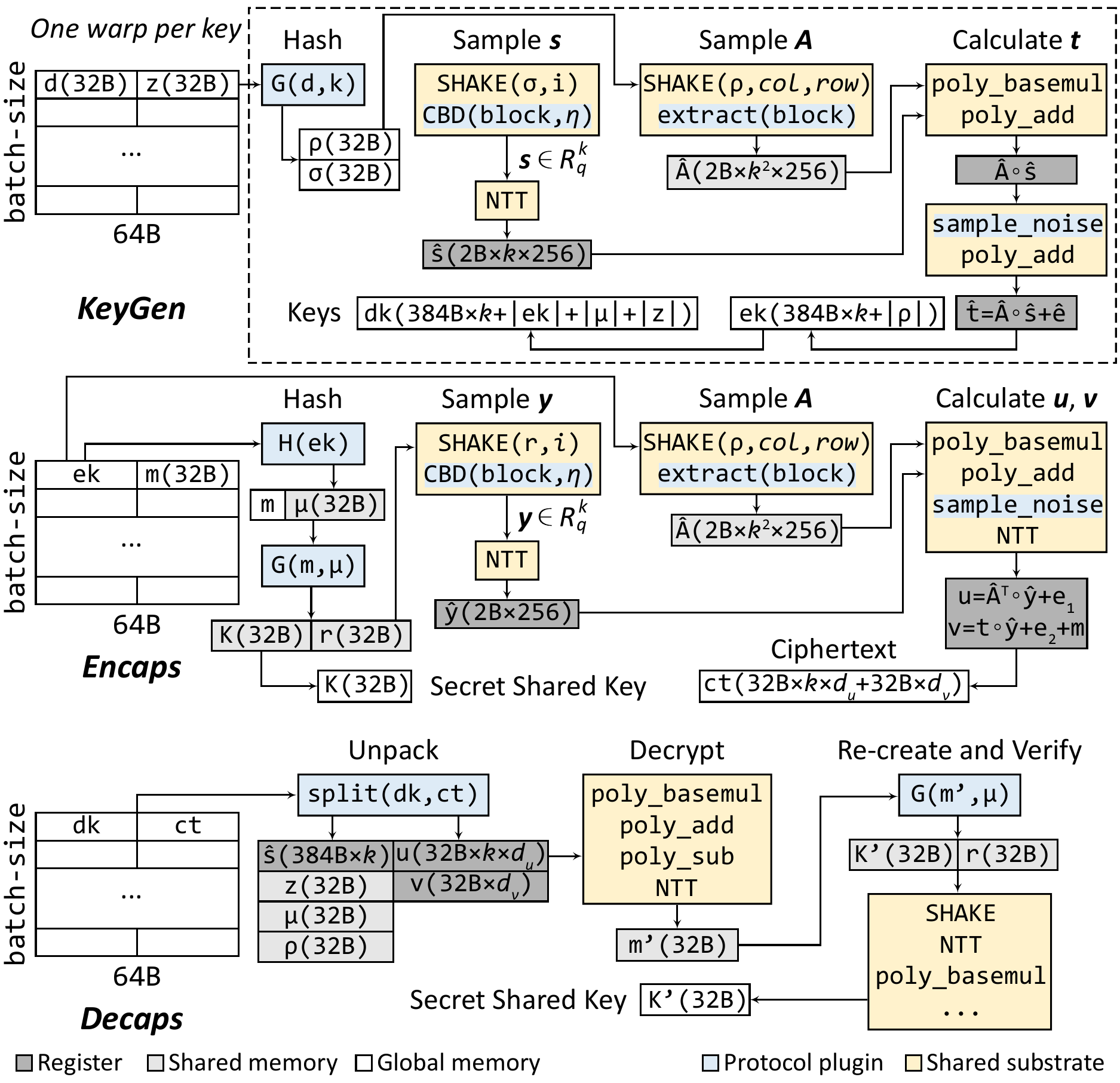}
    \vspace{-0.25in}
    \caption{Operators and dataflow of the Kyber instantiation.}
    \label{fig:kyber_instantiation}
    \vspace{-0.1in}
\end{figure}

\subsection{Kyber: One Fused Kernel}

The Kyber instantiation follows the standard KEM decomposition into key
generation, encapsulation, and decapsulation, using the operators of the ML-KEM
standard~\cite{nist2024fips203}. It sits at the fused end of the axis: the
compiler fuses the entire per-key computation -- sampling, hashing, NTT and ring
arithmetic, and packing -- into a \emph{single warp-level kernel}, with no
global-memory handoff between stages.

As shown in Figure~\ref{fig:kyber_instantiation}, each warp processes one key
from the batch. The 32 lanes split each 256-coefficient polynomial across
registers (8 coefficients per lane), and the fused stages execute cooperatively
within the warp in lockstep. The Kyber-only additions are sampling, packing and
extraction, and hashing; based on the size of each intermediate, the compiler
places it in registers, shared memory, or global memory, avoiding unnecessary
memory traffic.

\subsection{Dilithium: Warp Specialization}

Dilithium reuses the same substrate and plugin structure, following the ML-DSA
standard~\cite{nist2024fips204}. Its per-key work is heavier, so a key maps to a
\emph{warpgroup} rather than a single warp, moving it one step up the axis.

\begin{figure}[t]
    \centering
    \includegraphics[width=\linewidth]{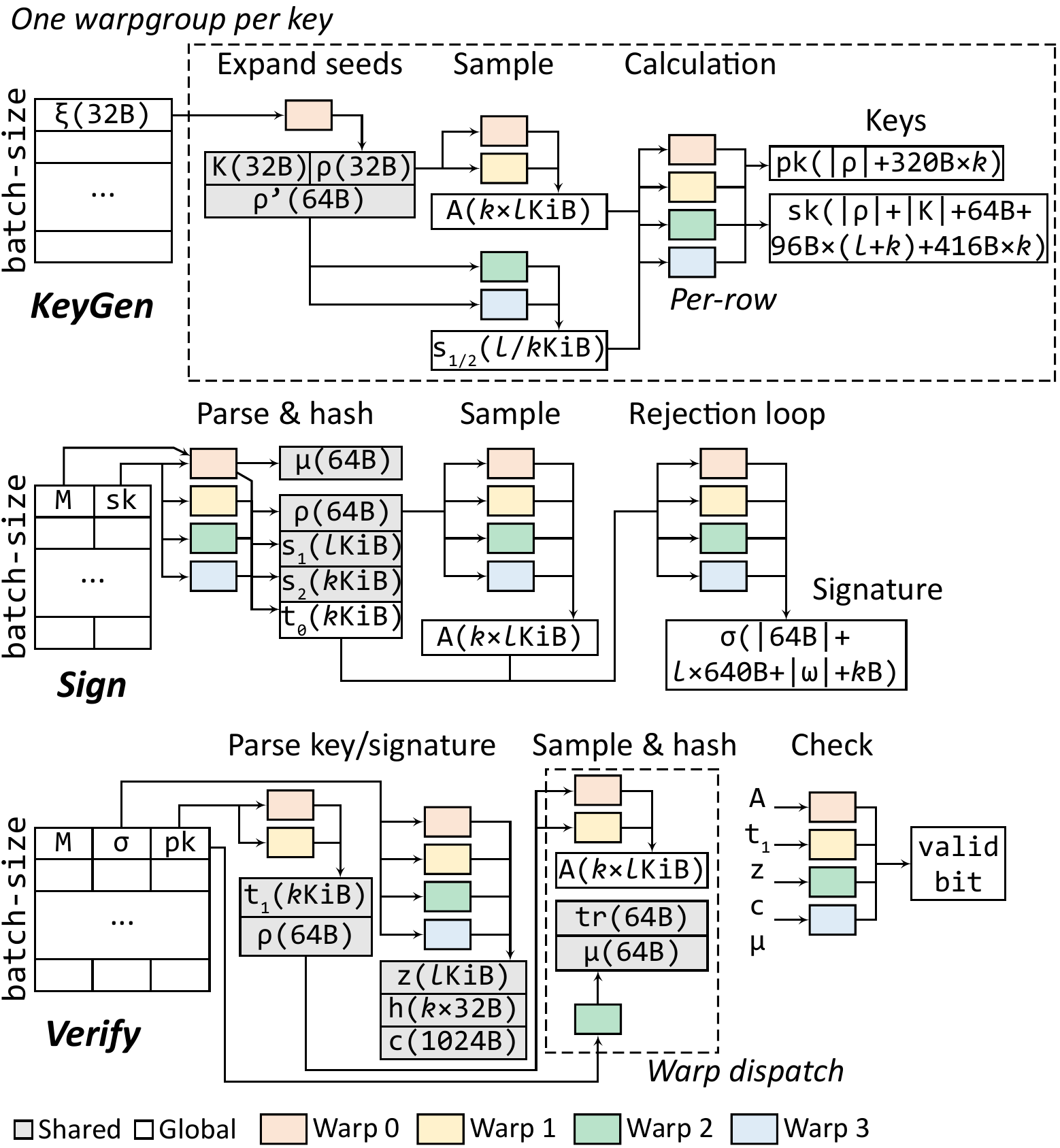}
    \vspace{-0.25in}
    \caption{Warp distribution of the Dilithium instantiation.}
    \label{fig:dilithium_instantiation}
    \vspace{-0.15in}
\end{figure}

The larger unit does more than add lanes: it exposes scheduling within the
group. While the NTT and polynomial substrate run at warpgroup granularity,
lighter stages such as sampling need only a warp, so independent stages at warp
granularity can be co-scheduled onto disjoint warps and run concurrently -- %
\emph{warp specialization}.
Figure~\ref{fig:dilithium_instantiation} highlights this warp distribution rather
than reproducing the operators, which follow the standard.  We quantify its
effect in \S~\ref{sec:sensitivity}.

\subsection{LaBRADOR: Orchestrated Fused Stages}

LaBRADOR is a full prover, and its intermediates are far too large to keep in an
SM's registers and shared memory. The computation therefore \emph{naturally
partitions into a few stages}, with global memory carrying data across stage
boundaries. This is the orchestrated end of the axis, and it is a matter of
scale, not a failure of fusion: each stage is itself a fused kernel of dozens of
static ops, compiled through the same pipeline as Kyber. The prover thus reduces
to a short sequence of stages -- commitment, aggregation, amortization -- with
only the large witness and garbage vectors living in global memory between them.

\begin{figure}[t]
    \centering
    \includegraphics[width=\linewidth]{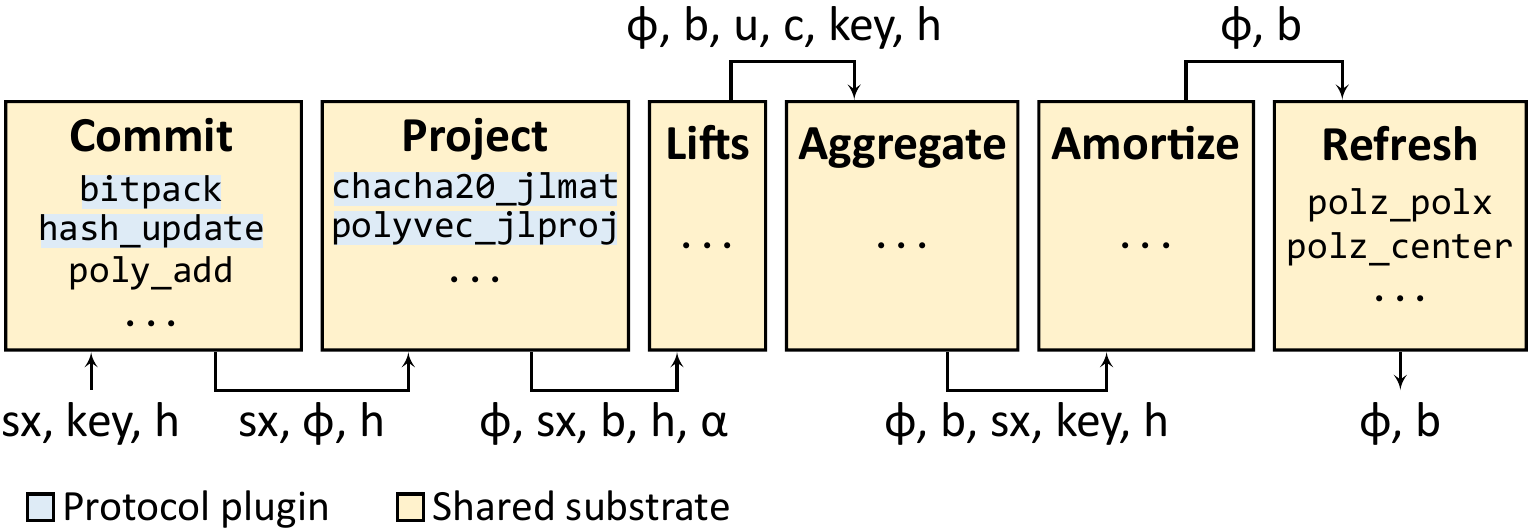}
    \vspace{-0.3in}
    \caption{LaBRADOR instantiation with stage boundaries.}
    \label{fig:labrador_instantiation}
    \vspace{-0.2in}
\end{figure}

As shown in Figure~\ref{fig:labrador_instantiation}, the orchestration is
stage-bounded, and each stage is a fused kernel much like Kyber KeyGen. The
commitment and decomposition pipelines are not hand-written: they are composed
from the shared substrate -- polynomial arithmetic and representation
transitions -- and fused by the compiler. Only genuinely non-polynomial work
(hashing and challenge, ChaCha20 for projection matrix sampling, \texttt{polz} bitpacking) is written by hand.

\begin{table}[b]
\vspace{-0.2in}
    \centering
    \small
    \setlength{\tabcolsep}{5pt}
    \begin{tabular}{lll}
        \hline
        \multicolumn{3}{c}{\textbf{Shared substrate}}\\
        \hline
        \multicolumn{3}{l}{polynomial arithmetic: NTT/INTT, add, mul, scale, reduce}\\
        \multicolumn{3}{l}{representation transitions: polx/polz decompose \& lift}\\
        \multicolumn{3}{l}{Keccak/SHAKE; register \& shared-memory I/O}\\
        \hline
        \multicolumn{3}{c}{\textbf{Protocol-specific}}\\
        \hline
        \textbf{Kyber} & \textbf{Dilithium} & \textbf{LaBRADOR}\\
        \hline
        noise sampling   & XOF sampling      & ChaCha20 \\
        hash derivation  & hash/challenge    & hash/challenge \\
        pack/compress    & bitpack/parse     & polz bitpacking \\
                         & power2round       &  \\
        \hline
    \end{tabular}
    \caption{Operators in cross-protocol instantiation.}
    \label{tab:cross-protocol}
    \vspace{-0.2in}
\end{table}

\myparagraph{One substrate across the execution spectrum} The three
instantiations trace one axis -- warp, warpgroup, and orchestrated stages -- served
by a single substrate and pipeline. Table~\ref{tab:cross-protocol} makes the
split concrete: the shared substrate carries the bulk of every protocol, and each
scheme adds only a small set of hand-written, non-polynomial operators. The
generality thus rests on \circled{1} the separation of shared substrate from
protocol-specific plugins, \circled{2} high-level configuration such as the warp
versus warpgroup layout, and \circled{3} an execution scheme -- from fully fused
to orchestrated -- chosen to match each protocol. Supporting a new protocol then
amounts to supplying its handful of non-polynomial operators, while parallel
decomposition and hardware mapping are inherited from the substrate unchanged.

\begin{table}[t]
    \centering
    \small
    \setlength{\tabcolsep}{4pt}
    \begin{tabular}{lcccccc}
        \hline
        Workload & Degree & Modulus & Bit width & dtype & CRT \\
        \hline
        Kyber-512 (L1)    & 256 & $3329$       & 12 & \texttt{int16} & No  \\
        Kyber-768 (L3)   & 256 & $3329$       & 12  & \texttt{int16} & No  \\
        Kyber-1024 (L5)  & 256 & $3329$       & 12  & \texttt{int16} & No  \\
        Dilithium-44 (L2) & 256 & $8380417$    & 23 & \texttt{int32} & No  \\
        Dilithium-65 (L3) & 256 & $8380417$    & 23 & \texttt{int32} & No  \\
        Dilithium-87 (L5) & 256 & $8380417$    & 23 & \texttt{int32} & No  \\
        LaBRADOR-40  & 64  & $2^{40}-195$ & 40 &  \texttt{int16} & Yes \\
        LaBRADOR-48  & 64  & $2^{48}-59$  & 48 &  \texttt{int16} & Yes \\
        \hline
    \end{tabular}
    \caption{Workload parameter summary.}
    \label{tab:eval-workload-params}
    \vspace{-0.2in}
\end{table}

\section{Evaluation}
\label{sec:evaluation}

ALCHEMY's premise is that a modular, auto-parallelizing compiler can turn one
shared substrate into kernels that rival hand-tuned code across structurally
different protocols. Our evaluation tests this along four questions that follow
the compiler's own logic. \circled{1} Does automatic operator fusion recover the
benefit of a hand-written monolithic kernel? \circled{2} Do the compiler's
mapping decisions yield competitive end-to-end throughput on broadly different
protocols? \circled{3} Can those key contract-enabled optimizations be isolated
and shown to drive the wins? \circled{4} Does the modular split reduce the code
a new protocol must add?  We take these in turn -- microbenchmark, end-to-end
protocol throughput, sensitivity study, code size.

\subsection{Methodology}

\myparagraph{Workloads} Table~\ref{tab:eval-workload-params} lists the
workloads: three security levels each for Kyber and Dilithium and two modulus
sizes for LaBRADOR. Kyber and Dilithium follow their
specifications~\cite{nist2024fips203,nist2024fips204}, and the LaBRADOR
parameters are inherited from the reference implementation
LaZer~\cite{lyubashevsky2024lazer}. Although LaBRADOR uses much wider moduli --
40 and 48 bits -- a CRT decomposition into small, NTT-friendly primes keeps each
coefficient in an \texttt{int16} element.  Every ALCHEMY result below is checked
for functional correctness against the corresponding baseline.

\myparagraph{Environment} Table~\ref{tab:eval-system-config} details the
environment. All GPU implementations run on an NVIDIA RTX 5090 with 32\,GB of
GDDR7 memory; the LaZer CPU baseline for LaBRADOR runs on Intel Xeon Platinum
8378C, which provides the AVX-512 and AES extensions LaZer is optimized for.
Unless noted otherwise, every GPU measurement uses the same machine and software
stack listed in the table~\ref{tab:eval-system-config}.

\begin{table}[t]
    \centering
    \small
    \setlength{\tabcolsep}{4pt}
    \begin{tabularx}{\linewidth}{@{}lX@{}}
        \hline
        \multicolumn{2}{@{}l}{\textbf{GPU}} \\
        \hline
        GPU & NVIDIA GeForce RTX 5090; 170 SMs @ 2.5\,GHz boost;
              96\,MB L2; 32\,GB GDDR7 @ 1.79\,TB/s \\
        CPU & Intel Core i9-14900K; 24 cores / 32 threads @ up to
              5.6\,GHz; 36\,MB L3 \\
        Host mem. & 64\,GiB DDR5 \\
        \hline
        \multicolumn{2}{@{}l}{\textbf{CPU with AVX-512 for LaZer}} \\
        \hline
        CPU & Intel Xeon Platinum 8378C; 38 cores / 76 threads @ up to 3.6\,GHz;
              57\,MB L3; AVX-512, AES-NI \\
        Host mem. & 32\,GiB \\
        \hline
        \multicolumn{2}{@{}l}{\textbf{Software}} \\
        \hline
        OS & Ubuntu 24.04.4 LTS \\
        GPU stack & NVIDIA driver 580.82.07; CUDA toolkit 12.8 \\
        Compiler & CMake 3.28.3; GCC/G++ 13.3.0 \\
        Python & Python 3.12.3; PyTorch 2.10.0 \\
        \hline
    \end{tabularx}
    \caption{System configuration used in all experiments.}
    \label{tab:eval-system-config}
    \vspace{-0.2in}
\end{table}

\myparagraph{Baselines}
We choose the following baselines:
\begin{itemize}
    \item cuPQC~\cite{cupqc_sdk}, a state-of-the-art GPU
        implementation of Kyber and Dilithium as NVIDIA's official SDK.
    \item ML-Cube~\cite{zhou2025ml}, a GPU implementation
        of Kyber and Dilithium that maps arithmetic onto tensor cores.
    \item ATPQC~\cite{ono2021automatic}, a GPU implementation and
        automatic-parameter-tuning framework for Kyber.
    \item LaZer~\cite{lyubashevsky2024lazer}, a CPU implementation of
        the reference implementation ecosystem around LaBRADOR.
\end{itemize}

\subsection{Performance Analysis}

\begin{figure}[t]
    \centering
    \includegraphics[width=\linewidth]{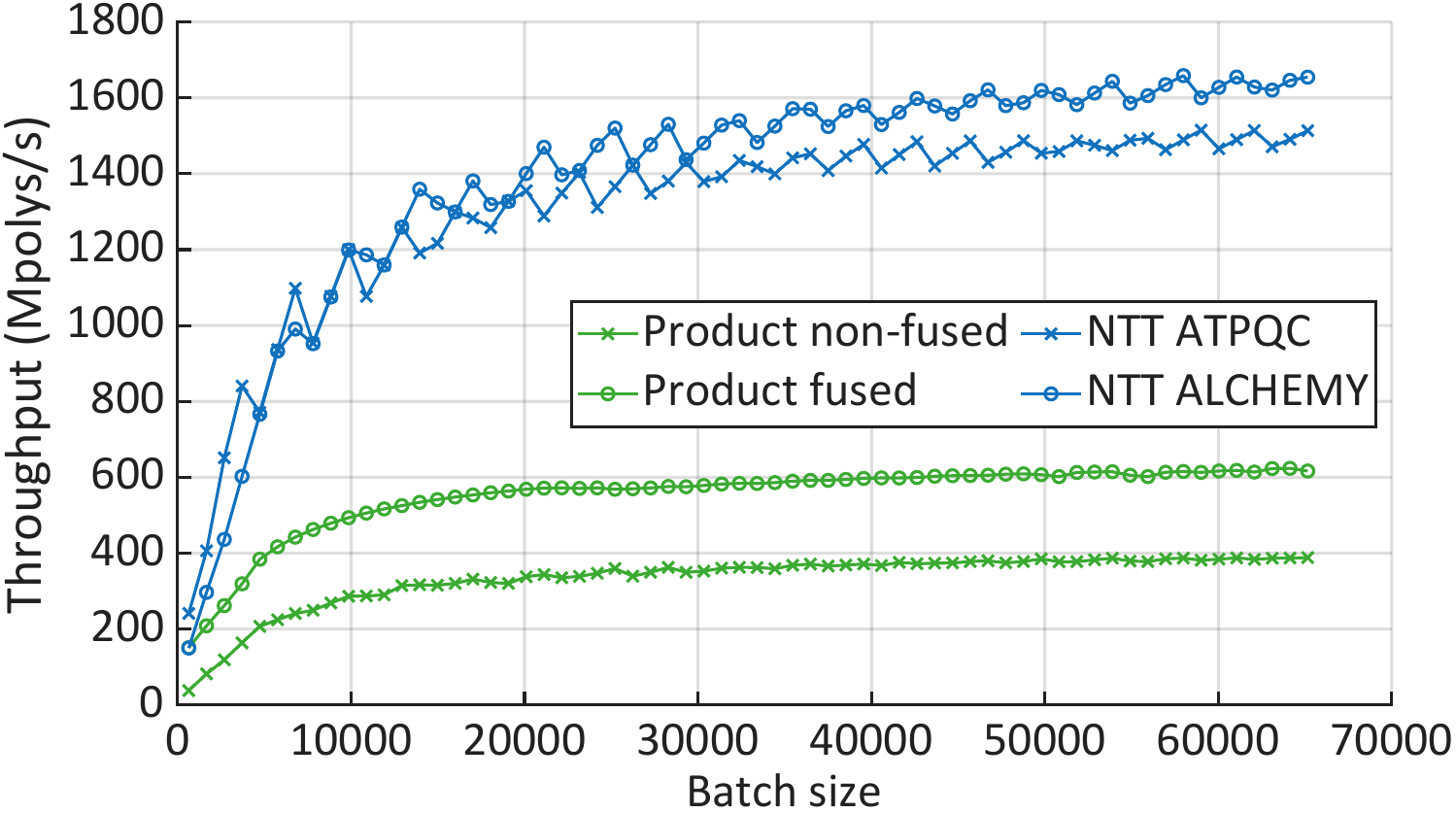}
    \vspace{-0.2in}
    \caption{Throughput of NTT and fused-kernel.}
    \label{fig:kyber_ntt}
    \vspace{-0.2in}
\end{figure}

\myparagraph{Operator quality and automatic fusion}
We begin with the polynomial product -- two NTTs, a pointwise multiplication, and
one INTT -- the running example of \S~\ref{sec:compilation-pipeline}. It is the
simplest workload here, but it isolates the two things the compiler must get
right before any protocol can be fast: the quality of a single generated
operator, and its ability to fuse a chain of them.
Figure~\ref{fig:kyber_ntt} sweeps batch size and reports both.

We first isolate a single operator, the NTT, the dominant kernel in every lattice
protocol. The upper curves compare ALCHEMY's compiler-generated NTT against the
hand-optimized ATPQC one: the two are comparable at small batch
sizes, and as the GPU fills ALCHEMY pulls ahead, reaching
1.09$\times$. That a \emph{generated} operator
reaches and exceeds a hand-tuned one shows the substrate is competitive at the
level of an individual operator, before any cross-operator scheduling.

We then fuse the whole \texttt{ntt}--\texttt{mul}--\texttt{intt} chain as one
kernel and the lower curves in Figure~\ref{fig:kyber_ntt} report its throughput
against unfused ones. Fusion keeps every intermediate in registers, cutting
global-memory traffic and lifting throughput by 58.8\% at large
batch sizes. Crucially, this kernel is not hand-assembled: the compiler derives
it from the structured contract by exactly the path of
\S~\ref{sec:compilation-pipeline}, so the same savings carry over unchanged to
protocols we never tuned by hand.

\begin{table*}[t]
    \centering
    \small
    \setlength{\tabcolsep}{4pt}
    \begin{threeparttable}
        \begin{tabular}{ccccccccccccccccccc}
            \hline
            \multirow{3}{*}{Backend}&
                \multicolumn{9}{c}{Kyber}&\multicolumn{9}{c}{Dilithium} \\
            \cline{2-19}
            &\multicolumn{3}{c}{KeyGen}&
                \multicolumn{3}{c}{Encaps}&
                \multicolumn{3}{c}{Decaps}&
                \multicolumn{3}{c}{KeyGen}&
                \multicolumn{3}{c}{Sign}&
                \multicolumn{3}{c}{Verify} \\
            \cline{2-19}
            &L1&L3&L5&L1&L3&L5&L1&L3&L5&L2&L3&L5&L2&L3&L5&L2&L3&L5  \\
            \hline
            ATPQC&
                8.68&6.06&4.15&4.07&3.20&2.52&3.79&2.66&2.13&
                -\tnote{a}&-&-&-&-&-&-&-&- \\
            ML-Cube\tnote{b}&
                19.2&11.7&7.04&17.9&10.2&6.22&15.9&9.30&5.81&
                -\tnote{c}&-&1.29&-&-&0.73&-&-&1.34 \\
            cuPQC&
                20.2&22.1&12.4&20.4&17.2&11.0&19.3&17.7&10.7&
                13.1&9.21&5.85&1.72&1.30&0.93&9.64&7.01&3.87 \\
            ALCHEMY&
                27.4&27.8&17.9&23.2&22.1&15.7&23.6&21.2&15.0&
                14.2&8.76&5.62&2.39&1.39&1.05&10.0&7.30&4.93 \\
            \hline
            ALCHEMY vs. cuPQC &
                1.36&1.26&1.44&1.14&1.28&1.43&1.22&1.20&1.40&
                1.08&0.95&0.96&1.39&1.07&1.13&1.04&1.04&1.27 \\
            Geomean&\multicolumn{9}{c}{\textbf{1.30$\times$ (Kyber)}}&
                \multicolumn{9}{c}{\textbf{1.10$\times$ (Dilithium)}} \\
            \hline
        \end{tabular}
        \begin{tablenotes}
            \item[a] ATPQC is dedicated to Kyber and does not support
                Dilithium.
            \item[b]  We scaled ML-Cube throughput \emph{up} by $1.3\times$
            as \# SM from 128 on RTX 4090 to 170 on our RTX 5090.
            This is a close proxy for these integer, compute-bound kernels,
            and favors the baseline. Numbers in the table already reflect this scaling.
            \item[c] ML-Cube reports Dilithium throughput only for level 5.
        \end{tablenotes}
    \end{threeparttable}
    \caption{Throughput (Mops/s) comparison of end-to-end Kyber and Dilithium
        operations at batch size 65536.}
    \label{tab:kyber_dilithium_result}
    \vspace{-0.2in}
\end{table*}

\begin{figure}[t]
    \centering
    \includegraphics[width=\linewidth]{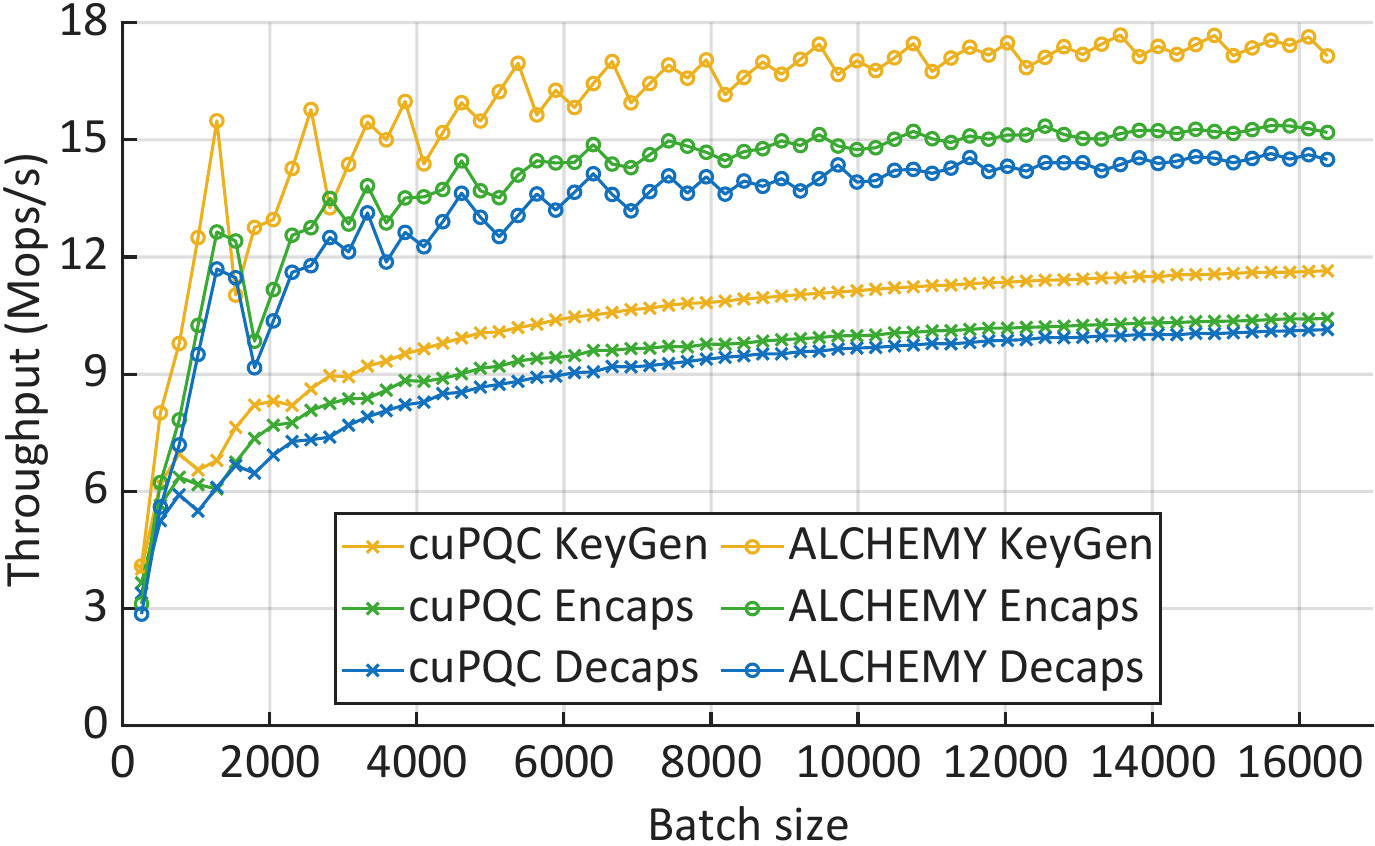}
    \vspace{-0.2in}
    \caption{Kyber (L5) throughput varying with batch size.}
    \label{fig:kyber_throughput}
    \vspace{-0.2in}
\end{figure}

\myparagraph{Kyber end-to-end performance} Figure~\ref{fig:kyber_throughput}
compares the throughput of ALCHEMY and cuPQC for different Kyber operations at
security level 5 (variant 1024). ALCHEMY leads cuPQC consistently across the
whole batch-size range, and both curves follow the same shape and stabilize at
large batch sizes with a speedup of 1.28$\times$.

Table~\ref{tab:kyber_dilithium_result} reports all three variants at batch size
65536, large enough for throughput to be stable. Against cuPQC, the strongest
GPU baseline, ALCHEMY reaches a geometric-mean speedup of 1.30$\times$ across
the Kyber operations and security levels; against ATPQC it is 5.6$\times$
faster, and against the SM-count-corrected ML-Cube 2.0$\times$. That ALCHEMY
leads even cuPQC -- the state-of-the-art official PQC SDK from NVIDIA --
indicates the gains come from how work is scheduled, not from a single
arithmetic optimization.

Profiling attributes that scheduling win to one compiler decision: ALCHEMY maps
each Kyber instance to a single warp rather than a barrier-coupled warpgroup,
removing synchronization from the critical path. This raises the number of
independent keypairs in flight per SM from 6 to 16, so warp-level parallelism
hides the Keccak permutation latency that otherwise stalls the cooperative
warpgroup layout. This is exactly the protocol-scope mapping question raised in
\S~\ref{sec:background-challenges} and Table~\ref{tab:mapping-evidence}-B: the
best mapping is context-dependent, and for Kyber the compiler settles on the
warp mapping enabled by the structured contract
-- a decision a hand-written kernel fixes once and cannot
revisit easily.

\begin{figure}[t]
    \centering
    \includegraphics[width=\linewidth]{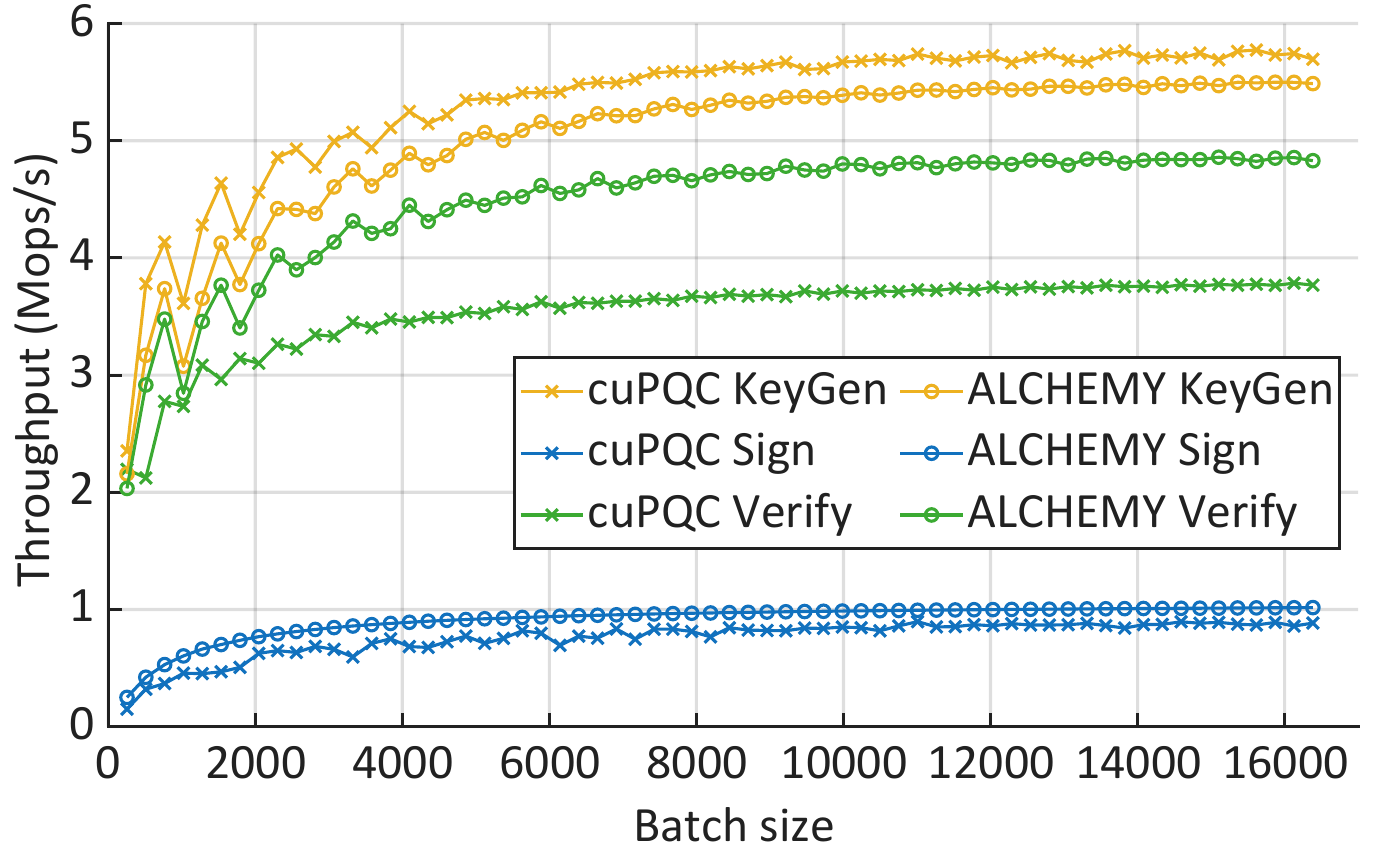}
    \vspace{-0.2in}
    \caption{Dilithium (L5) throughput varying with batch size.}
    \label{fig:dilithium_throughput}
    \vspace{-0.2in}
\end{figure}

\myparagraph{Dilithium end-to-end performance}
Figure~\ref{fig:dilithium_throughput} compares the performance of ALCHEMY and
cuPQC for Dilithium. Both backends also become stable at large batch sizes, so
we evaluate throughput comprehensively at a large batch size.

Table~\ref{tab:kyber_dilithium_result} also lists Dilithium throughput across
security levels and operations. At batch size 65536 ALCHEMY reaches a
geometric-mean speedup of 1.10$\times$ over cuPQC, and against ML-Cube at level 5
it is 4.4$\times$ faster on key generation, 3.7$\times$ on verification, and
1.4$\times$ on signing. The margin over cuPQC is narrower than for Kyber,
especially in key generation, and the reason ties back to the mapping axis of
\S~\ref{sec:instantiation}: Dilithium's per-keypair state is too large for a
single warp, so the compiler must map a key to a warpgroup, whose cooperative
execution reintroduces synchronization that Kyber's warp mapping avoided. Rather
than accept that overhead, the compiler recovers throughput with warp
specialization -- overlapping the heterogeneous stages inside the warpgroup -- %
which is exactly the knob we isolate in \S~\ref{sec:sensitivity}. The remaining
gap is a code-generation cost of the warpgroup path, not a structural limit, and
ALCHEMY still leads cuPQC and every other GPU implementation we compare against.

\begin{figure}[t]
    \centering
    \includegraphics[width=\linewidth]{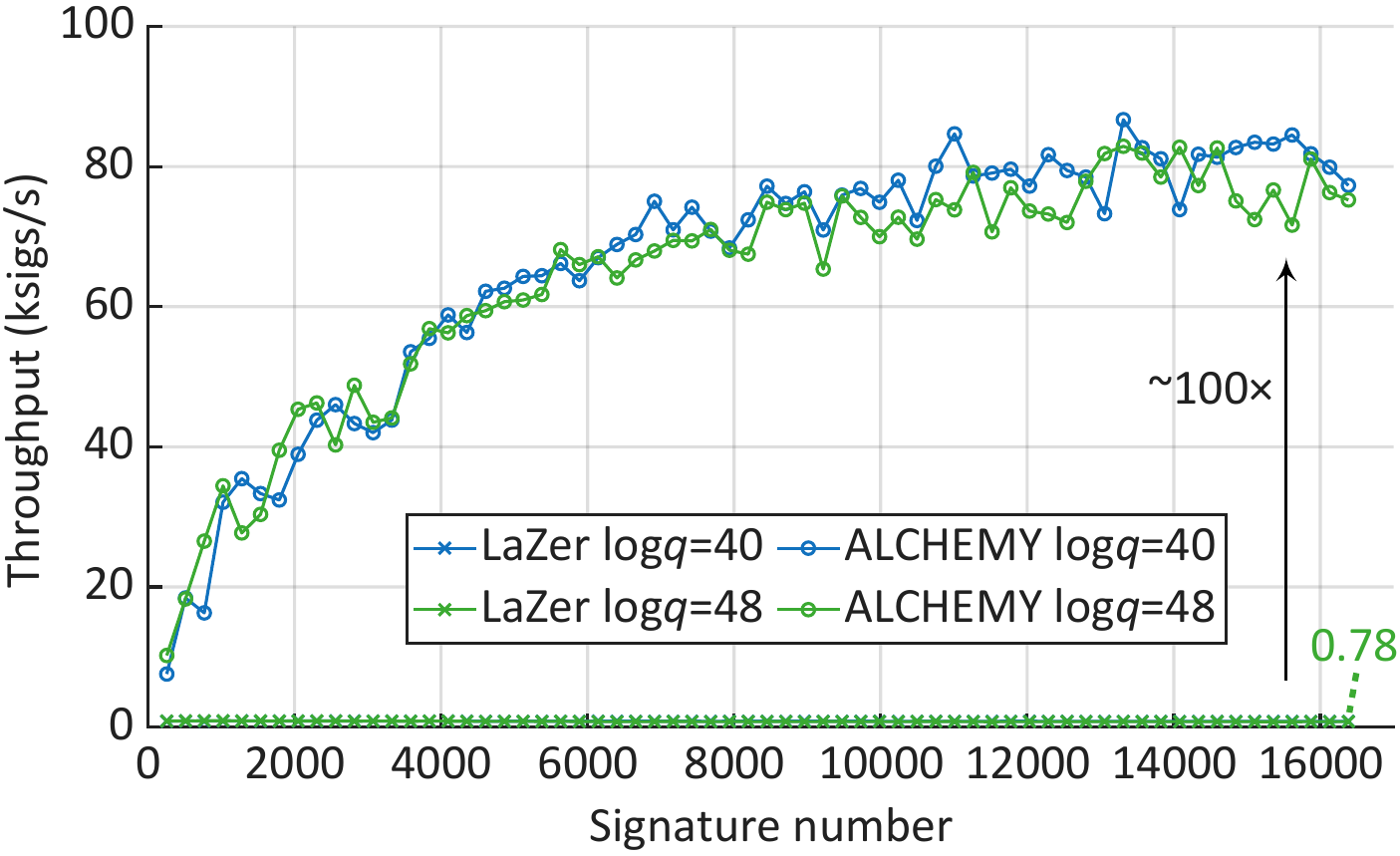}
    \vspace{-0.3in}
    \caption{Aggregate-signature throughput.}
    \label{fig:labrador_throughput}
    \vspace{-0.2in}
\end{figure}

\begin{figure}[t]
    \centering
    \includegraphics[width=\linewidth]{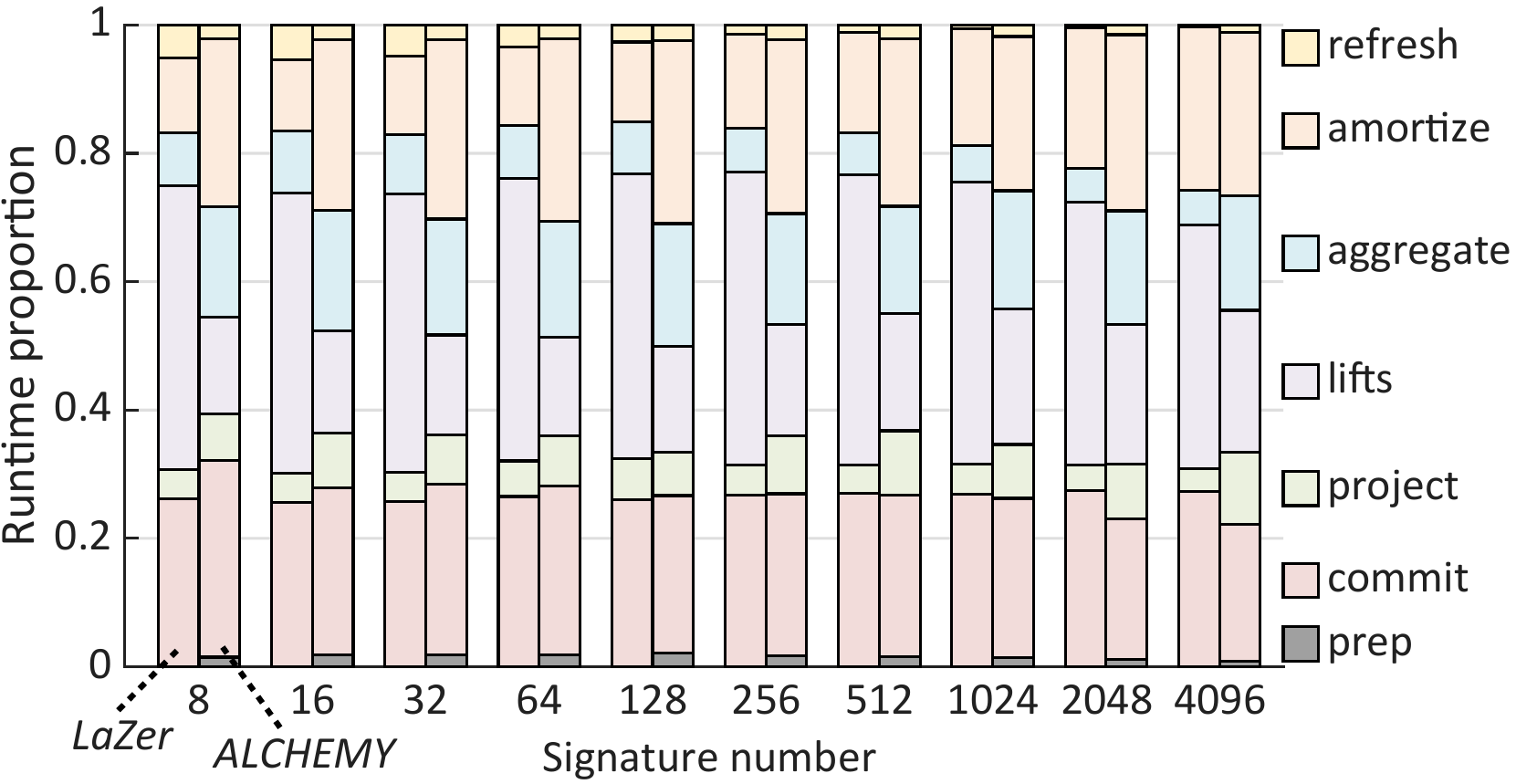}
    \vspace{-0.3in}
    \caption{Aggregate-signature time breakdown($\log q=48$).}
    \label{fig:labrador_breakdown}
    \vspace{-0.2in}
\end{figure}

\myparagraph{LaBRADOR end-to-end performance} LaBRADOR is the sternest test of
the claim that one substrate generalizes: it is a full prover, far more complex
than a KEM or a signature, and it has no efficient GPU implementation to compare
against.  We use a Falcon-shaped aggregate-signature proving workload as the
end-to-end benchmark for LaBRADOR.  Figure~\ref{fig:labrador_throughput} shows
that at large job counts ALCHEMY reaches a stable throughput roughly 100$\times$
that of the LaZer CPU baseline.  The gain is what the GPU's massive parallelism
should deliver once the prover is expressed in a form a compiler can schedule --
and reaching it required no new substrate, only the orchestrated composition of
fused stages described in \S~\ref{sec:instantiation} and some protocol-specific
operators plugged into the modular interface.

Because LaBRADOR runs as orchestrated stages rather than one fused kernel, we
also break runtime down by stage. Figure~\ref{fig:labrador_breakdown} plots each
stage's share of runtime for LaZer and ALCHEMY. Two things stand out. The
per-stage proportions barely move with the signature count, so the orchestration
scales cleanly rather than being dominated by one stage at scale. And the shift
in proportions from LaZer to ALCHEMY is largest at the lift stage, marking it as
where the GPU's parallelism buys the most over the CPU. This kind of per-stage
attribution is possible precisely because LaBRADOR runs as separate stages; in
the fully fused Kyber and Dilithium kernels the stages are merged into one
launch, so their individual costs are no longer separable.

\subsection{Sensitivity Study}
\label{sec:sensitivity}

The end-to-end results credit the compiler's decisions; now we isolate the
two critical optimizations that the structured contract specifically enables,
turning each on and off in place so its contribution can be read directly.

\myparagraph{Lazy reduction} Lazy reduction defers the modular reductions in a
polynomial accumulation loop: instead of reducing every multiply-add back into
the field, it accumulates in a wider, temporarily unreduced register and reduces
once at the end. It is safe only because the contract exposes the loop's trip
count statically, which lets the pass determine that overflow is provably
impossible if reduction is delayed -- the same static structure that makes the
transformation automatic rather than a hand proof.

\begin{table}[t]
    \centering
    \small
    \setlength{\tabcolsep}{4pt}
    \begin{threeparttable}
        \begin{tabular}{cccc}
            \hline
            Stage     & Lazy reduction off & Lazy reduction on & Speedup \\
            \hline
            Prep      &  0.73 &  0.73 & 1.00$\times$ \\
            Commit    & 59.71 & 44.31 & \textbf{1.35$\times$} \\
            Project   & 17.31 & 17.38 & 1.00$\times$ \\
            Lifts     & 53.26 & 52.03 & 1.02$\times$ \\
            Aggregate & 34.23 & 31.69 & \textbf{1.08$\times$} \\
            Amortize  & 72.22 & 42.29 & \textbf{1.71$\times$} \\
            Refresh   &  0.86 &  0.86 & 1.00$\times$ \\
            \textbf{Total}\tnote{a} & \textbf{263.22} &
                \textbf{214.26} & \textbf{1.23$\times$}\\
            \hline
        \end{tabular}
        \begin{tablenotes}
            \item[a] Total runtime also includes host setup overhead such as
                inter-stage gaps, synchronization, and post-stage tails.
        \end{tablenotes}
    \end{threeparttable}
    \caption{Aggregate-signature runtime (ms) measured with lazy reduction
        on/off. \# Signatures = 16Ki, $\log q=48$.}
    \label{tab:lazy_reduce_sensitivity}
    \vspace{-0.2in}
\end{table}

The pass therefore helps exactly where a kernel exposes long, matchable
accumulation -- the commitment, aggregation and
amortization of LaBRADOR -- and is inert where
accumulation is short and unrolled, as in Kyber and Dilithium, so we measure it
on the aggregate-signature benchmark. Table~\ref{tab:lazy_reduce_sensitivity}
bears this out: the commit, aggregate, and amortize stages speed up by
1.35$\times$, 1.08$\times$, and 1.71$\times$, for a 1.23$\times$ overall speedup
(18.6\% less runtime), while stages without such loops are untouched. This is
the same optimization behind LaBRADOR's end-to-end throughput above.

\myparagraph{Warp specialization}
The second knob is warp specialization, which the contract enables by declaring
which stages are independent: once that is explicit, the compiler can place
heterogeneous stages on disjoint warps within a warpgroup and let them run
concurrently, rather than serializing them. It is the mechanism we credited for
recovering Dilithium's warpgroup throughput above, so we isolate it there.

\begin{table}[t]
    \centering
    \small
    \setlength{\tabcolsep}{4pt}
    \begin{threeparttable}
        \begin{tabular}{cccc}
            \hline
            Operation & Dispatch off & Dispatch on & Improved \\
            \hline
            KeyGen L2 & 12821 & 14328 & 1.12$\times$ \\
            KeyGen L3 &  8080 &  8838 & 1.09$\times$ \\
            KeyGen L5 &  5491 &  5698 & 1.04$\times$ \\
            Verify L2 &  8837 & 10120 & 1.14$\times$ \\
            Verify L3 &  6566 &  7361 & 1.12$\times$ \\
            Verify L5 &  4565 &  4998 & 1.09$\times$ \\
            \hline
        \end{tabular}
    \end{threeparttable}
    \caption{Throughput (k/s) of Dilithium KeyGen and Verify measured
        with warp specialization on/off. Batch size = 64Ki.}
    \label{tab:warp_dispatch_sensitivity}
    \vspace{-0.2in}
\end{table}

Table~\ref{tab:warp_dispatch_sensitivity} turns it on and off for Dilithium key
generation and verification, the two operations rich in independent stages.
Throughput improves by up to 1.14$\times$, with the largest gains at the lower
security levels, where more keypairs fit per SM and there is more independent
work to overlap. This is the compiler-side source of the Dilithium margins in
Table~\ref{tab:kyber_dilithium_result}, and it applies wherever a protocol
exposes such heterogeneous, independent stages.

\subsection{Code Size Analysis}

Performance is only half of ALCHEMY's premise; the other half is that the same
substrate lets a new protocol be built with far less code yet still achieve high
performance. We measure this with lines of code under three categories:
\circled{1} the shared \emph{substrate}---the CUDA ALCHEMY provides and its
compiler generates, reused unchanged across protocols; \circled{2} the
\emph{plugin}---hand-written device CUDA that ALCHEMY cannot generate and a
developer must supply (sampling, packing, GPU-challenge hashing, and JL
projection); and \circled{3} the \emph{protocol code}---the structured contract
kernels ALCHEMY compiles plus the host orchestration. To a protocol developer
the substrate is a black box invoked as-is; only the plugin and protocol code
must actually be written.

Table~\ref{tab:code_size_analysis} reports the counts; only ATPQC and LaZer can
be compared, as cuPQC and ML-Cube are closed-source. A single $16{,}467$-line
substrate is reused across all three protocols, so each new scheme adds only a
small hand-written plugin ($1.4$--$2.4$K lines) plus its protocol code. The
payoff is starkest at the extremes: Kyber reaches higher throughput than the
hand-tuned ATPQC while its plugin is under a third of ATPQC's size ($1397$ vs.\
$5188$), and LaBRADOR---a full prover---is expressed in a $2395$-line plugin and
$7594$ lines of protocol code against LaZer's $39535$, roughly a $4\times$
reduction, while running about $100\times$ faster thanks to the massive
parallelism of the GPU. Reuse, in short, costs nothing in performance.

\section{Related Work}
\label{sec:related-work}

\myparagraph{Effective but largely scheme-specific GPU acceleration for
    lattice-based cryptography}
Recent GPU implementations report strong throughput for individual lattice
protocols, including Kyber-focused designs~\cite{zhou2024convkyber,ji2024hi},
Dilithium-focused designs~\cite{shen2025cuml,shen2024high}, and
Falcon-focused designs~\cite{lee2024high,dai2025golf}. A common pattern
across these works is heavy protocol-specific co-design: kernels, layouts,
and scheduling choices are tightly tuned to one arithmetic profile and one
control-flow structure. As a result, performance gains are substantial, but
transfer across protocols is limited, and the engineering effort must be
repeated when moving to a new construction.

\myparagraph{Fragmented system and compiler support across kernel families}
Prior systems work has shown that batching, fusion, and architecture-aware
lowering are essential for high GPU utilization in cryptographic
workloads~\cite{gao2022cunh,fan2023tensorfhe,zhou2025ml}. However, most
existing methods are still organized around a fixed algorithm family or a
narrow set of kernels. They do not provide a unified substrate and
compilation contract that can simultaneously express the ring-structured
operators needed by KEMs, signatures, and prover-centric workloads.

\myparagraph{Underexplored Lattice-SNARK-oriented acceleration}
The current GPU lattice-crypto literature concentrates on encryption and signature
pipelines, while lattice-based SNARK provers receive little attention despite
their growing importance~\cite{beullens2023labrador,nguyen2024greyhound}.
This gap exists because prover workloads combine deep arithmetic
pipelines with irregular phase structure, making them a stronger test of
system-level generality than a single KEM or signature path.

\myparagraph{Position of this work}
ALCHEMY closes these gaps with a single compiler architecture. Rather than
co-design each protocol as a bespoke GPU implementation, it separates lattice
arithmetic as a shared substrate from GPU scheduling and protocol logic.
Protocol-specific operations remain explicit through the modular operator
interface. We exercise this architecture on a comprehensive set of protocols.

\begin{table}[t]
    \centering
    \small
    \setlength{\tabcolsep}{4pt}
    \begin{threeparttable}
        \begin{tabular}{cccccc}
            \hline
            \multirow{3}{*}{Protocol} & \multirow{2}{*}{ATPQC} &
                \multirow{2}{*}{LaZer} & \multicolumn{3}{c}{ALCHEMY} \\
            \cline{4-6}
            & & & Substrate\tnote{a} & Plugin & Protocol \\
            & CUDA & C & CUDA & CUDA & Python \\
            \hline
            Kyber     & 5188 & -     & \multirow{3}{*}{16467} & 1397 & 873  \\
            Dilithium & -    & -     &                        & 1942 & 869  \\
            LaBRADOR  & -    & 39535 &                        & 2395 & 7594 \\
            \hline
        \end{tabular}
        \begin{tablenotes}
            \item[a] Shared substrate, generated/provided by ALCHEMY and reused
                unchanged across all protocols; counted once.
        \end{tablenotes}
    \end{threeparttable}
    \caption{Code size of ALCHEMY vs. baselines.}
    \label{tab:code_size_analysis}
    \vspace{-0.2in}
\end{table}
\section{Conclusion}
\label{sec:conclusion}

Lattice-based cryptography now spans not only KEMs and signatures, but also
richer proving-oriented constructions. This breadth makes per-protocol GPU
engineering increasingly costly and brittle. ALCHEMY addresses this problem at
the compilation level by separating three concerns that handwritten
implementations entangle: a typed, ring-aware polynomial substrate captures
reusable arithmetic; protocol-specific orchestration is expressed in a
high-level language; and an MLIR-based lowering pipeline maps those operators
to fused GPU code.

Study shows that ALCHEMY achieves geomean speedups of 1.30$\times$ and
1.10$\times$ over cuPQC for Kyber and Dilithium (up to 1.44$\times$), and
provides the first efficient GPU implementation of LaBRADOR, with roughly
100$\times$ the throughput of the CPU baseline. More broadly, this work argues
for a shift from isolated hand-tuned kernels toward reusable,
protocol-spanning compilation infrastructure. Important next steps include
broader cross-device portability, stronger side-channel-aware compilation
policies, and expansion to additional lattice-based proof systems and
higher-level primitives.

\section*{Acknowledgements}

ChatGPT was utilized to improve the expression of portions of this work, help
create figures, and generate testing scripts. The authors reviewed and
validated all AI-assisted material and accept full responsibility for the
final manuscript.

\bibliographystyle{ACM-Reference-Format}


\end{document}